\documentclass[11pt]{article}

\PassOptionsToPackage{table,xcdraw}{xcolor}

\usepackage{arxiv}

\usepackage{comment}
\usepackage[caption=false,subrefformat=parens,labelformat=parens]{subfig}

\usepackage{mathtools}
\usepackage{booktabs}
\usepackage{graphicx}%
\usepackage{multirow}%
\usepackage{amsmath,amssymb,amsfonts}%
\usepackage{mathrsfs}%
\usepackage{xcolor}%
\usepackage{textcomp}%
\usepackage{listings}%
\usepackage{algorithm}
\usepackage{algpseudocode}
\usepackage[T1]{fontenc}
\usepackage{amsthm}
\usepackage{newtxtext,newtxmath}
\usepackage{bm}
\usepackage{anyfontsize}
\usepackage{nicefrac}
\usepackage{microtype}
\usepackage{tikz}
\usetikzlibrary{arrows.meta,positioning,calc,fit,backgrounds,shapes.geometric}
\usepackage{hyperref}
\usepackage[title,page]{appendix}
\usepackage{natbib}
\allowdisplaybreaks
 \bibpunct[, ]{(}{)}{,}{a}{}{,}%
\let\originalleft\left
\let\originalright\right
\renewcommand{\left}{\mathopen{}\mathclose\bgroup\originalleft}
\renewcommand{\right}{\aftergroup\egroup\originalright}

\newcommand{\ex}[2]{{\ifx&#1& \mathbb{E} \else \underset{#1}{\mathbb{E}} \fi \left(#2\right)}}
\newcommand{\pr}[2]{{\operatorname*{\mathbb{P}}_{#1} \paren{#2}}}
\newcommand{\var}[2]{{\ifx&#1& \mathrm{Var} \else \underset{#1}{\mathrm{Var}} \fi \left(#2\right)}}

\newcommand{\paren}[1]{{\left ( {#1} \right)}}

\newcommand{\R}{\mathbb{R}}

\newcommand{\cG}{\mathcal{G}}

\newcommand{\cL}{\mathcal{L}}
\newcommand{\cM}{\mathcal{M}}
\newcommand{\cN}{\mathcal{N}}

\newcommand{\by}{\pmb{y}}
\newcommand{\bx}{\pmb{x}}
\newcommand{\bv}{\pmb{v}}
\newcommand{\bz}{\pmb{z}}

\newcommand{\bg}{\pmb{g}}

\theoremstyle{plain}
\newtheorem{thm}{Theorem}
    
    \newtheorem{lem}[thm]{Lemma}
    \newtheorem{prop}[thm]{Proposition}

\newcommand{\restatename}{}
\newtheorem*{restated}{\restatename}
\newenvironment{restatement}[2]{\renewcommand{\restatename}{#1}\begin{restated}[#2]}{\end{restated}}

\title{MRes-PIFM: Physics-Informed Flow Matching for Multi-Resolution Molecular Backmapping}

\author{
  Yuling Yang\\
  Department of Mechanical and Industrial Engineering\\
  Northeastern University, Boston, MA, USA\\
  \texttt{yang.yulin@northeastern.edu}
  \And
  Wei Xie\thanks{Corresponding author. Email: \texttt{w.xie@northeastern.edu}}\\
  Department of Mechanical and Industrial Engineering\\
  Northeastern University, Boston, MA, USA\\
  \texttt{w.xie@northeastern.edu}
  \And
  Paul C. Whitford\thanks{Corresponding author. Email: \texttt{p.whitford@neu.edu}}\\
  Center for Theoretical Biological Physics\\
  Department of Physics\\
  Northeastern University, Boston, MA, USA\\
  \texttt{p.whitford@neu.edu}
}

\date{}

\begin{document}

\maketitle

\begin{abstract}
Molecular dynamics (MD) simulations often employ coarse-grained (CG) models to access larger spatial and temporal scales. However, recovering all-atom (AA) structures from CG representations, commonly referred to as backmapping, remains critical for accurate energetic, thermodynamic, and kinetic analyses. Existing generative backmapping methods struggle to simultaneously satisfy CG constraints, transfer across CG resolutions, and preserve physical realism.
We introduce MRes-PIFM, a physics-informed, SE(3)-equivariant flow-matching framework for molecular backmapping that generates AA structures directly on the CG constraint manifold induced by a null-space decomposition of the CG mapping operator.
By decoupling resolution-specific CG mappings from a shared full-space velocity field, MRes-PIFM rigorously enforces CG constraints throughout the generative process while naturally enabling transfer across diverse CG resolutions.
We further derive manifold-conditioned probability densities and score functions that yield both supervised and unsupervised physics-informed learning objectives for aligning flow dynamics with molecular energetics.
Experiments on fast-folding proteins and DNA-protein complexes demonstrate state-of-the-art backmapping performance. MRes-PIFM substantially reduces steric clashes, improves recovery of DNA base-pair geometries, and generates structures with enhanced geometric accuracy and physical plausibility relative to existing methods. Collectively, these results establish MRes-PIFM as a unified, physically grounded, and transferable generative learning framework for molecular backmapping across heterogeneous coarse-grained resolutions.
\end{abstract}


\section{Introduction}
Molecular dynamics (MD) simulations are a fundamental tool for investigating biomolecular structure, dynamics, and interactions. While all-atom (AA) models provide detailed molecular representations, their high computational cost limits simulations of large systems and long timescales.
Coarse-grained (CG) models address this limitation by grouping multiple atoms into simplified interaction sites or beads, enabling simulations at substantially larger spatial and temporal scales while reducing computational expense~\citep{whitford2025simulating}. However, this simplification can sacrifice atomistic detail required for downstream analyses such as structural characterization, binding free-energy estimation, and mechanistic interpretation. Recovering AA structures from CG representations, known as \textit{backmapping}, is therefore a critical component of multiscale mechanistic-hybrid
modeling,
bridging CG efficiency and AA-level fidelity across biomanufacturing modalities,
including monoclonal antibodies \citep{wang2025multi,zeng2026glycomac}, cell and gene therapies \citep{wang2024metabolic,zheng2024stochastic,cheng2026intracellular}, vaccines \citep{KeqiIVT}, and nanoparticle delivery systems \citep{yang2025multi}.

Traditional backmapping approaches reconstruct atomistic coordinates using geometric rules or fragment libraries followed by energy minimization or molecular dynamics relaxation to resolve steric clashes and local inconsistencies~\citep{wassenaarGoingBackwardFlexible2014}. 
While effective, these methods are computationally expensive and often difficult to generalize across molecular systems and CG representations. Recent machine learning (ML) approaches bypass costly relaxation by directly learning the backmapping distribution with generative models, including variational autoencoders (VAEs)~\citep{yang2023chemically},
diffusion models~\citep{jones2023diamondback,waltmannMSBackMultiscaleBackmapping2025},
and flow matching~\citep{jones2025flowback,berlaga2025flowback}. Despite notable progress, four fundamental challenges remain.

\textbf{(C1) Geometric Consistency.}
For atom-selection CG schemes such as \(C_{\alpha}\) representations, selected atoms coincide with CG beads, allowing generation to focus only on unresolved atoms.
In contrast, center-of-mass (COM) mappings widely used for nucleic acids and proteins impose global linear constraints on AA coordinates~\citep{hinckleyExperimentallyinformedCoarsegrained3sitepernucleotide2013,chakraborty2018sequence,levi2017quantifying}. Existing generative models operate largely in unconstrained Euclidean spaces and therefore cannot guarantee exact satisfaction of these constraints.

\textbf{(C2) Multi-Resolution Transferability.} Different biological questions often require different CG resolutions. Existing methods typically encode the chosen CG protocol implicitly through model inputs, forcing the network to repeatedly learn known coarse-grained information rather than focusing on unresolved atomistic degrees of freedom. This limits both training efficiency and transfer across resolutions.

\textbf{(C3) Statistical Consistency.} An ideal backmapping model should recover the conditional Boltzmann distribution of AA structures given CG coordinates. In practice, finite training data and model approximation errors can produce discrepancies between the learned and true conditional distributions. Consequently, generated samples may fail to capture the structural heterogeneity and uncertainty of the underlying AA ensemble.

\textbf{(C4) Physical Plausibility.} Generated structures should reflect not only geometric compatibility with the target CG configuration but also physical plausibility. Without energetic guidance, generative models may produce structures that are geometrically reasonable yet physically unrealistic~\citep{arts_two_2023,plainer2025consistent}.

To address these challenges, we propose Multi-Resolution Physics-Informed Flow Matching (MRes-PIFM), an SE(3)-equivariant flow matching framework defined directly on CG constraint manifolds via a null-space decomposition. Our main contributions are:
\begin{enumerate}
    \item \textbf{Flow matching on constraint manifolds (C1).} We formulate flow matching on linear CG constraint manifolds, derive closed-form conditional densities and scores, and establish that trajectories remain on the manifold during both training and sampling. Generated structures therefore satisfy CG constraints exactly, and learning is restricted to the unresolved degrees of freedom.

    \item \textbf{Multi-resolution transfer (C2).} By decoupling the CG mapping operator from a shared atomistic velocity field, a single generator transfers across CG protocols, enabling efficient multi-resolution learning of molecular structure.

    \item \textbf{Physics-informed regularization (C3, C4).} Building on the score function, we introduce a supervised force-alignment loss and an unsupervised continuity regularizer that promote physically plausible structure generation.

    \item \textbf{Empirical results.} On protein and DNA--protein benchmarks, MRes-PIFM substantially reduces steric clashes, improves bond geometry and DNA base-pair recovery.
\end{enumerate}

\begin{figure}[t]
    \centering
    \includegraphics[width=.96\linewidth]{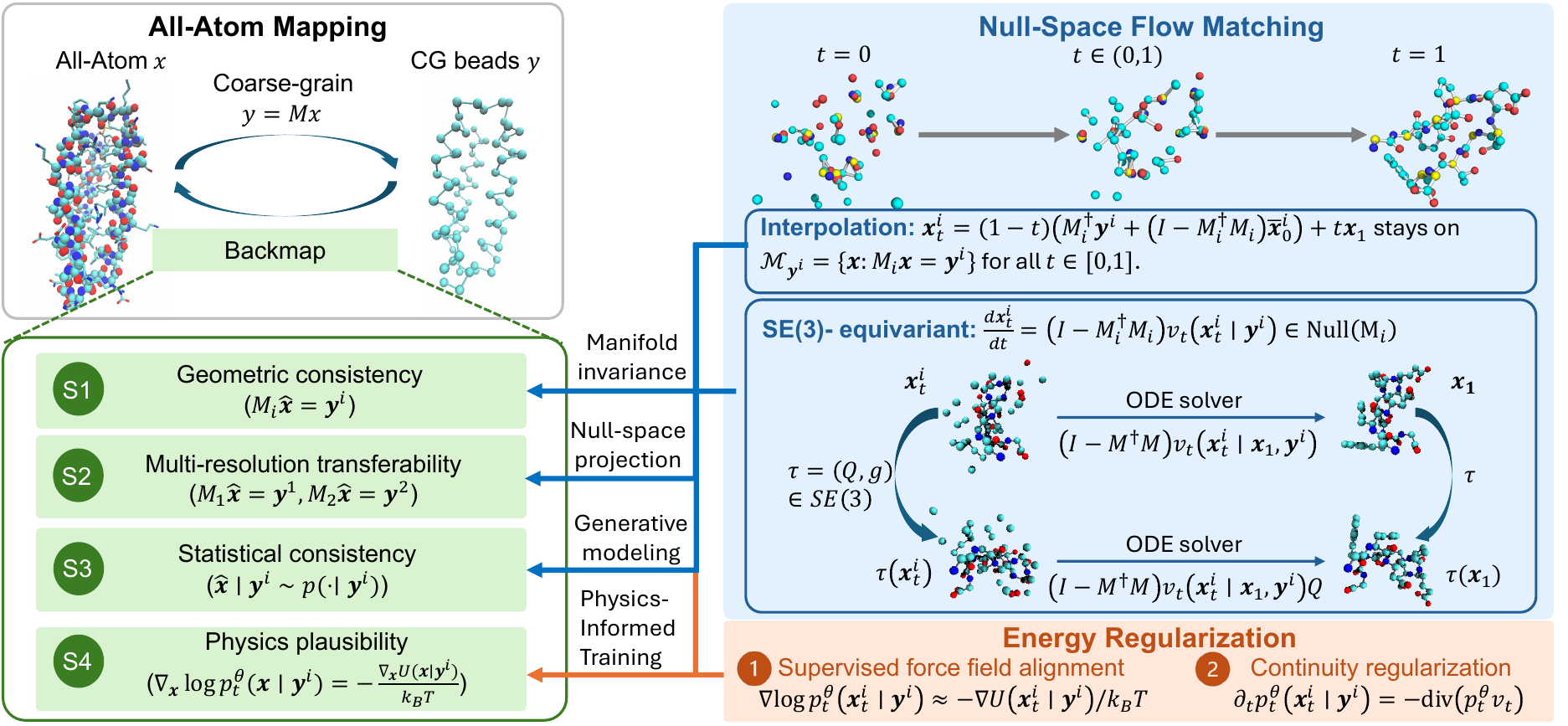}
    \caption{Overview of MRes-PIFM.
    (Left) Given coarse-grained coordinates, MRes-PIFM reconstructs all-atom structures while exactly preserving CG constraints. (Top Right) Null-space flow matching generates SE(3)-equivariant trajectories on the constraint manifold.
    (Bottom Right) Physics-informed regularization combines supervised force-field alignment and unsupervised continuity losses. Arrows indicate how each component enforces requirements S1--S4.}
    \label{fig:framework}
\end{figure}

\section{Preliminaries}
\subsection{Molecular Trajectory Backmapping}
Molecular dynamics (MD) generates molecular trajectories by numerically integrating the equations of motion.
For a system with \(n\) atoms, let $(\bx^p(s),\bx^v(s))\in \R^{n\times 6}$ denote the atomic positions and velocities at time \(s\). Under equilibrium conditions, these states are distributed according to the Boltzmann distribution,
\begin{align}
    \mu(\bx^p(s),\bx^v(s))\propto \exp\left(-\frac{U(\bx^p)+K(\bx^v)}{k_B T}\right),\nonumber \\
    \mu(\bx^p)=\int \mu(\bx^p,\bx^v)\,d\bx^v\propto \exp\left(-\frac{U(\bx^p)}{k_B T}\right),
    \label{eq.U_x}
\end{align}
where \(U\) and \(K\) denote the potential and kinetic energies, respectively, \(k_B\) is the Boltzmann constant, and \(T\) is the temperature. Molecular trajectories are commonly generated using Langevin dynamics:
\begin{align*}
    m_j\,d\bx_j^v &=-\nabla_{\bx_j^p} U\,dt-\gamma m_j\bx_j^vdt+\sqrt{2m_j\gamma k_B T}\,dB_t,
\end{align*}
with $ d\bx^p=\bx^vdt$, where \(j=1,2,\ldots,n\) indexes atoms, \(m_j\) is the mass of atom \(j\), \(\gamma\) is the friction coefficient, and \(B_t\) denotes standard Brownian motions representing thermal fluctuations.
Since backmapping concerns molecular configurations, we focus exclusively on atomic positions and denote the all-atom coordinates by \(\bx=\bx^p\).

\subsubsection{Coarse-Grained Representations.}
Coarse-graining reduces the dimensionality of a molecular system by mapping groups of atoms to a smaller set of beads. Given all-atom coordinates \(\bx\in\mathbb{R}^{n\times3}\), the corresponding CG representation is
$
\by=M\bx\in\mathbb{R}^{N\times3},
$
where \(N\) is the number of CG beads and \(M\in\mathbb{R}^{N\times n}\) is the CG mapping matrix.
For bead \(J\), associated with atom set \(C_J\),
the mapping weights are
\(M_{J,j}=\frac{w_j}{\sum_{k\in C_J}w_k}\) if atom \(j \in C_J\), where \(w_j\) is the projection weight of atom \(j\)~\citep{wang_generative_2022}.

Let \(\mathcal{G}\) denote a molecular graph specified by atom and residue types and bond topology. The admissible CG mappings for \(\mathcal{G}\) are denoted by \(\psi(\mathcal{G}) = \{M_1, M_2,\dots, M_{m_\mathcal{G}}\}\).
Examples include \(C_\alpha\)-only, \(C_\alpha\)+side-chain center-of-mass (COM) used in MARTINI~\citep{souza2021martini} and AWSEM~\citep{lu2021openawsem}, and \(C_\alpha\)+N+side-chain COM employed by UNRES~\citep{liwoUnifiedCoarsegrainedModel2014}. Given an equilibrium AA distribution \(\mu(\bx)\), the CG distribution induced by mapping \(M_i\) is~\citep{noid_multiscale_2008}
\begin{equation}\label{eq:CG_prob}
    p(\by^i) = \int_{\bx}\mu (\bx)\delta(M_i\bx-\by^i)d\bx.
\end{equation}

\subsection{Conditional Flow Matching}

Let \(p_0(\bx_0|\by)\) be a known conditional prior distribution and \(p_1(\bx_1|\by)\) the target
conditional distribution. During training, conditional flow matching
(CFM)~\citep{lipmanFlowMatchingGuide2024,fanCFGZeroImprovedClassifierFree2025} learns a continuous transport from \(p_0\) to \(p_1\) by estimating a time-dependent velocity field.
The transport trajectory \(\bx_t\) evolves according to
\[
d\bx_t/dt = \pmb{v}^{\text{target}}(\bx_t\mid \bx_1,\by), \qquad t\in[0,1],
\]
where \(\pmb{v}^{\text{target}}(\cdot \mid \bx_1,\by)\) denotes the conditional target velocity field as a function of structure \(\bx_t\). Here, \(t\) represents the flow time of the generative process, from known prior to target distribution, and should not be confused with the physical time of a molecular dynamics trajectory.

Conditional flow matching learns a parameterized velocity field \(\bv_t^\theta(\bx_t,\by)\) by minimizing
\begin{align*}
\mathcal{L}_{\mathrm{CFM}}(\theta)
&=\mathbb{E}_{t,\,(\bx_0,\bx_1,\by)}\big\|\bv^{\theta}_t(\bx_t|\by)- \bv^{\text{target}}(\bx_t\mid \bx_1,\by)\big\|^2,
\end{align*}
where $t\sim\mathcal{U}[0,1]$,
\(\bx_0\sim p_0(\cdot\mid\by)\), and \((\bx_1,\by)\sim p_1\).
At inference, a sample is initialized from the conditional prior, \(\bx_0\sim p_0(\cdot\mid\by)\), and evolved according to
\[
{d\hat{\bx}_t}/{dt}
=
\bv_t^\theta(\hat{\bx}_t\mid \by).
\]
Integrating the ODE from \(t=0\) to \(t=1\) transports samples from the prior distribution \(p_0(\bx\mid\by)\) toward the target distribution \(p_1(\bx\mid\by)\), with the terminal state \(\hat{\bx}_1\) providing an approximate sample from \(p_1(\bx\mid\by)\).

For molecular backmapping, the learned flow should reconstruct only atomistic degrees of freedom unresolved by the CG representation while preserving the prescribed CG coordinates.
In addition, the velocity field should be informed by the underlying molecular energy landscape so that the generated structures are physically plausible. These requirements motivate the following problem formulation.

\section{Problem Formulation}
Given a CG observation \(\by^i\) generated by mapping operator \(M_i\), the goal of backmapping is to learn a conditional generative model \(p_\theta(\bx\mid\by^i)\) that approximates the corresponding AA equilibrium distribution. A desirable backmapping model should satisfy the following properties.

\paragraph{(S1) Geometric Consistency.}
Generated structures must satisfy the CG constraints:
$
    M_i \hat{\bx} = \by^i$ and $
\hat{\bx}\sim p_\theta(\bx\mid\by^i).
$
In addition, the model should be SE(3)-equivariant. Specifically, for any rotation \(Q\in\mathbb{R}^{3\times3}\) and translation \(\bg\in\mathbb{R}^{1\times3}\),
\begin{equation*}
    p_\theta(\bx \mid \by^i)
    =
    p_\theta(\bx Q + \bg \mid \by^i Q + \bg),
\end{equation*}
where \(+\bg\) denotes row-wise addition.

\paragraph{(S2) Multi-Resolution Transferability.} Let \(\psi(\cG)=\{M_1, M_2,\dots,M_{m_{\cG}}\}\) denote the set of admissible CG mappings for molecular graph \(\mathcal{G}\). A single generative model should generalize across all mappings in \(\psi(\mathcal{G})\), supporting multi-resolution backmapping without retraining for individual CG representations.

\paragraph{(S3) Statistical Consistency.}
Backmapped structures should reproduce the atomistic equilibrium distribution conditioned on the observed CG configuration.
Since $
p(\by^i\mid\bx)=\delta(M_i\bx-\by^i),
$
the corresponding conditional equilibrium distribution is
\(
p(\bx\mid\by^i)
=
\frac{\mu(\bx)\,\delta(M_i\bx-\by^i)}
{p(\by^i)}.
\)
A statistically consistent model should accurately approximate this distribution.

\paragraph{(S4) Physical Plausibility.}
Beyond matching the equilibrium distribution in Eq.~(\ref{eq.U_x}), the learned score function should remain consistent with the constrained energy landscape, ensuring that generated structures are physically plausible. At the flow endpoint \(t=1\), the score should satisfy
\begin{equation}\label{eq:thermo_cons}
    \nabla_{\bx} \log p^{\theta}_t(\bx\mid \by^i)=-\nabla_{\bx}U(\bx\mid \by^i)/k_BT,
\end{equation}
thereby matching the Boltzmann score associated with the constrained equilibrium ensemble.

To this end, we introduce \textit{Multi-Resolution Physics-Informed Flow Matching (MRes-PIFM)}, an SE(3)-equivariant generative framework that operates directly on CG constraint manifolds and satisfies these properties.

\section{Multi-Resolution Physics-Informed Flow Matching}

We introduce \textit{MRes-PIFM}, a multi-resolution, physics-informed flow-matching framework for molecular backmapping.
Specifically, we first formulate flow matching on CG constraint manifolds through a null-space decomposition, establish SE(3)-equivariance, and then introduce physics-informed regularization. An overview of the framework is shown in Figure~\ref{fig:framework}. The training and inference procedures are summarized in Algorithm~\ref{alg:train_sample} (Appendix~\ref{app:algorithm}).

\subsection{Multi-Resolution Flow Matching on CG Constraint Manifolds}
Motivated by null-space formulations developed for inverse problems and image generation~\citep{wang_zero-shot_2022}, we introduce a range-null-space decomposition that enforces CG constraints exactly by restricting generation to the null space of the CG mapping. Given a CG mapping matrix \(M_i\in \R^{N_i\times n}\), let \(M_i^\dagger \in \R^{n\times N_i}\) denote its Moore--Penrose pseudoinverse, satisfying \(M_iM_i^\dagger M_i=M_i\).
Define the null-space projector
$
P_i = {I}_n- M_i^\dagger M_i,$ where ${I}_n$ is the $n \times n$ identity matrix. Here, \(P_i\) satisfies that \(P_i^2=P_i.\) Any all-atom structure \(\bx\) can be decomposed as
\[
\bx
=
M_i^\dagger M_i \bx
+
P_i \bx,
\]
where the first term lies in the range space of \(M_i\) and the second lies in its null space.
Given CG coordinates \(\by^i\), we reconstruct the AA structure as \(\hat{\bx}_{\theta}=M_i^\dagger \by^i+P_i\bar{\bx}_{\theta}\), where \(\bar{\bx}_{\theta}\) is generated by a learned model. Since \(M_iP_i=0\), every sample satisfies \(M_i\hat{\bx}_{\theta}=\by^i\), guaranteeing exact satisfaction of the CG constraint in (S1).

Based on this decomposition, we define a unified multi-resolution flow-matching framework. Let
$
\mathcal{M}_{\by^i}
=
\{\bx\in\mathbb{R}^{n\times3}:M_i\bx=\by^i\}
$
denote the constraint manifold associated with \(\by^i\). Both endpoints lie on $\mathcal{M}_{\by^i}$: the initial state \(\bx_0^i = M_i^\dagger \by^i+P_i\bar{\bx}_0^i\) by construction, and the target AA structure \(\bx_1\) which satisfies \(M_i\bx_1=\by^i\). Here, \(\bar{\bx}_0^i\in\R^{n\times3}\) denotes an auxiliary initial state specified in Eq.~\eqref{eq:x_0}.
The target \(\bx_1\) is available only during training. At inference, \(\bx_1\) is unknown, and samples are generated from \(\by^i\) alone using the learned velocity field.
Since \(\mathcal{M}_{\by^i}\) is affine, linear interpolation preserves the constraint, yielding the conditional flow path
\begin{align}
    \bx^i_t &=(1-t)\bx_0^i+t\bx_1
    =(1-t)(M_i^\dagger\by^i+P_i\bar{\bx}_0^i)+t\bx_1.\label{eq:x_t}
\end{align}

This construction has a natural physical interpretation. For atom-selection CG mappings (e.g., \(C_\alpha\)), the selected atoms remain fixed while the unresolved atoms are transported toward their equilibrium configurations. For COM-based mappings, bead centroids remain fixed while constituent atoms expand from a coarse initialization to recover the correct internal geometry.

To initialize the flow, we construct a CG-informed broadcast representation $
\phi(\by^i;\mathcal{G})=S_i\by^i\in\mathbb{R}^{n\times3}$,
where \(S_i\) assigns each atom the coordinates of its corresponding CG bead. This atom-to-bead broadcasting strategy is widely used in classical and learning-based backmapping methods~\citep{souza2021martini,wang_generative_2022,jones2025flowback},
as it preserves coarse molecular geometry while providing a common atomistic representation across CG resolutions. Unlike white-noise initialization used in prior null-space methods~\citep{wang_zero-shot_2022,zhaoNullSpaceFlowMatching2026}, it provides a more informative starting point for generation.
We then add Gaussian noise \(\epsilon_n\) to model unresolved atomistic variability and define the initial state as
\begin{align}
\bx_0^i
&= M_i^\dagger\by^i+P_i\bar{\bx}_0^i=M_i^\dagger\by^i
+
P_i\bigl(\phi(\by^i;\mathcal{G})+\epsilon_n\bigr).
\label{eq:x_0}
\end{align}

Differentiating Eq.~\eqref{eq:x_t} yields the target velocity
\begin{align}
    d\bx^i_t/dt &=\bv_t(\bx_t^i\mid \bx_1, \by^i)
    = P_i\left[\bx_1-(\phi(\by^i;\cG)+\epsilon_n)\right].
    \label{eq:velocity}
\end{align}
Eq.~\eqref{eq:velocity} decomposes the velocity field into a mapping-dependent null-space projector \(P_i\) and a mapping-independent full-space atomistic displacement field
$\bx_1-\big(\phi(\by^i;\cG)+\epsilon_n\big)$.
MRes-PIFM restricts all trajectories to the CG constraint manifold, and thus geometric consistency is guaranteed. Moreover, transferring across CG resolutions is achieved by replacing the mapping matrix \(M_i\).

\subsection{Multi-Resolution Velocity Estimator}

Existing approaches typically use null-space projections as post-hoc corrections during inference~\citep{wang_zero-shot_2022, 
zhaoNullSpaceFlowMatching2026}. In contrast, MRes-PIFM trains a single velocity network shared across multiple CG resolutions. Given a flow state \(\bx_t^i\), the network predicts an unconstrained atomistic velocity \(\bv_t^\theta(\bx_t^i\mid\phi(\by^i;\cG),\cG)\), which is projected onto the null space of the \(i\)-th mapping:
\begin{align}
    d\hat{\bx}^{i}_t/dt = P_i\,\bv^\theta_t\big(\hat{\bx}^{i}_t\mid\phi(\by^i;\cG),\cG\big).
    \label{eq:multi_velocity}
\end{align}
The null-space projector \(P_i\) removes velocity components that modify the prescribed CG coordinates, ensuring the dynamics remain tangent to the constraint manifold \(\mathcal{M}_{\by^i}\). As a result,
$
M_i\hat{\bx}_t^i=\by^i$ for any
$
 t\in[0,1].
$

During training, the projected velocity field is learned by minimizing the null-space flow-matching objective
\begin{align}
    \cL_v^i(\theta)=\big\|&P_i\bv^\theta_t(\bx^i_t\mid \phi(\by^i;\cG),\cG)-\bv_t(\bx_t^i\mid \bx_1, \by^i)\big\|,
    \label{eq.loss_v}
\end{align}
which matches the projected model velocity to the target velocity on the constraint manifold.

\begin{figure}[t]
    \centering
    \includegraphics[width=.63\linewidth]{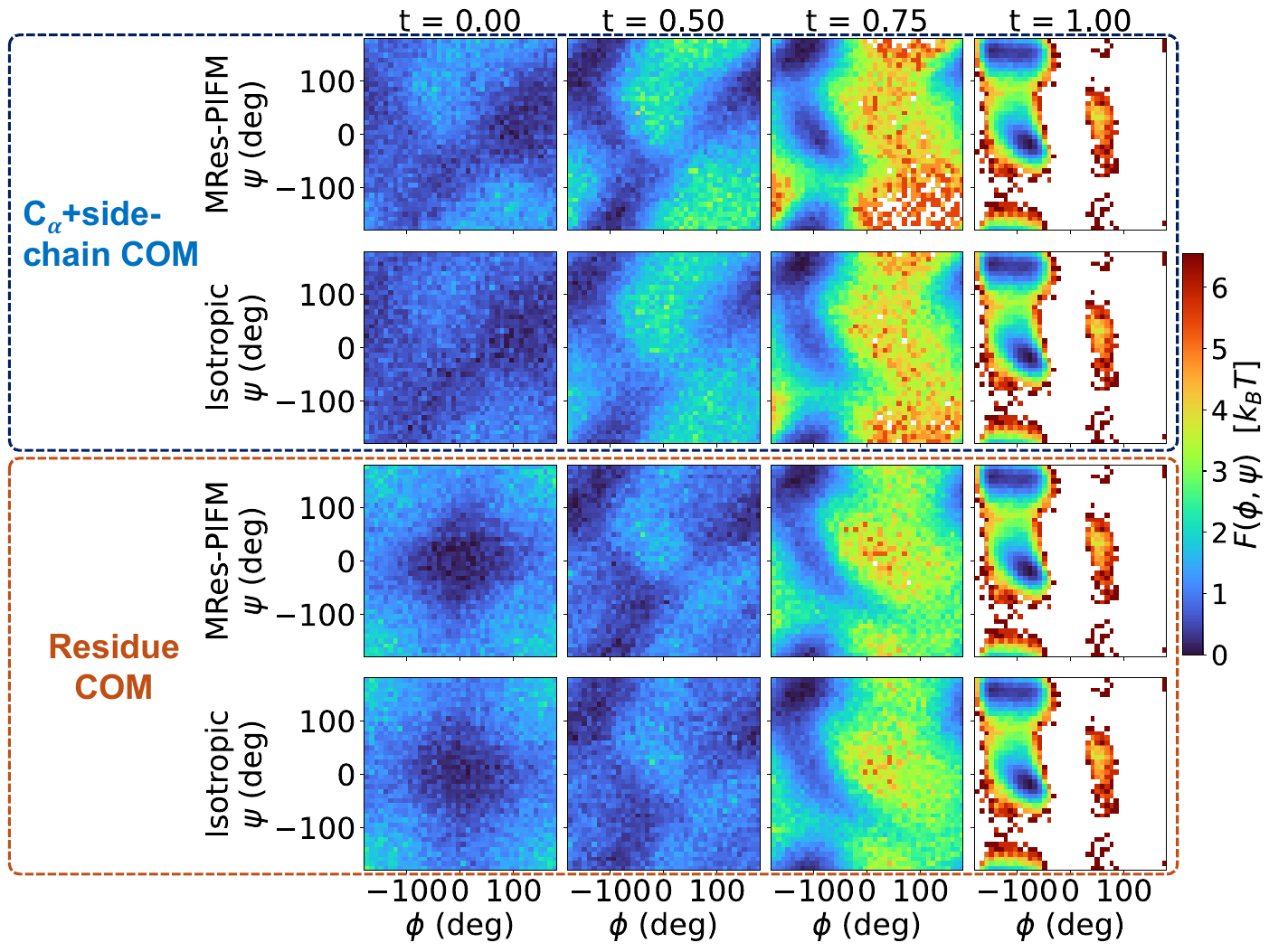}
    \caption{Comparison of MRes-PIFM and isotropic flow matching on the alanine-dipeptide Ramachandran free-energy landscape under two CG protocols: \(C_\alpha\)+side-chain COM and residue COM. Columns show the transported distribution from \(t=0\) to \(t=1\) (reference AA distribution).}
    \label{fig:iso}
\end{figure}

Figure~\ref{fig:iso} compares null-space and isotropic flows on the alanine-dipeptide Ramachandran landscape, represented by the free-energy surface over backbone dihedral angles \((\phi,\psi)\) under different CG mappings.
Throughout transport (\(t=0 \rightarrow 1\)), null-space flow modifies only unconstrained degrees of freedom, preserving the prescribed CG coordinates.
As a result, its intermediate trajectories remain more closely aligned with the target equilibrium landscape than those of isotropic flow, which perturbs both constrained and unconstrained coordinates.

\subsection{SE(3)-Equivariance}
The null-space formulation yields closed-form manifold densities and score functions, providing the basis for theoretical analysis and physics-informed regularization. We derive these quantities for MRes-PIFM and prove their SE(3)-equivariance.
For mapping \(M_i\), the initial state in Eq.~\eqref{eq:x_0} follows the degenerate Gaussian distribution,
\(
\bx_0^i \sim  \cN\left(M_i^\dagger \by^i+P_i\phi(\by^i;\cG),P_i\sigma_0^2 I\right),
\)
where \(\sigma_0^2\) denotes the variance of initial noise. Although singular in the ambient space, this distribution is supported on the constraint manifold \(\mathcal{M}_{\by^i}\), enabling closed-form characterization of the corresponding manifold density and score. For brevity, we omit the dependence on \(\cG\). The proofs are given in Appendix~\ref{app:theory}.

\begin{lem}[Manifold Density]\label{lem:density}
Assuming that \(M_i\) has full row rank, let \(U_i\) be an orthonormal basis of \(\mathrm{Null}(M_i)\) such that $U_iU_i^\top=P_i$.
For the MRes-PIFM trajectory on the constraint manifold \(\mathcal M_{\by^i}\), the conditional density of \(\bx_t^i\) with respect to the manifold volume measure is
\begin{align*}
    p_t^{\mathcal{M}_{\by^i}}(\bx_t^i\mid \bx_1,\by^i)
    &=\frac{1}{(1-t)^{3(n-N_i)}}p_{\epsilon_{n-N_i}}
    \left(
    U_i^\top
    \left(
    \frac{\bx_t^i-t\bx_1}{1-t}
    -\phi(\by^i)
    \right)
    \,\middle|\, \bx_1,\by^i
    \right),
\end{align*}
for all $t\in[0,1)$.
\end{lem}

\begin{prop}[Manifold Score]\label{prop:score}
Under the assumptions of Lemma~\ref{lem:density}, the corresponding manifold score is
\begin{align}
    &\nabla_{\bx_t^i}
    \log p_t^{\mathcal{M}_{\by^i}}(\bx_t^i\mid \bx_1,\by^i)
   =
    -\frac{1}{(1-t)\sigma_0^2}
    U_iU_i^\top
    \left(
    \frac{\bx_t^i-t\bx_1}{1-t}
    -\phi(\by^i)
    \right).
    \label{eq:manifold_score}
\end{align}
\end{prop}
The closed-form density and score fully characterize the flow on the constraint manifold. We further show that they preserve molecular symmetries.
\begin{thm}[SE(3)-Equivariance]\label{thm:se3_equivariance}
For any rigid transformation \((Q,\bg)\in\mathrm{SE}(3)\), write
\(\tilde{\bz}=\bz Q+\bg\) for \(\bz\in\{\bx_t^i,\bx_1,\by^i\}\), where addition of \(\bg\) is row-wise.
Then the manifold density is invariant and the manifold score is equivariant:
\begin{align*}
p_t^{\cM_{\tilde{\by}^i}}(\tilde{\bx}_t^i\mid\tilde{\bx}_1,\tilde{\by}^i)
&= p_t^{\cM_{\by^i}}(\bx_t^i\mid\bx_1,\by^i),\\
\nabla_{\tilde{\bx}_t^i}\log p_t^{\cM_{\tilde{\by}^i}}(\tilde{\bx}_t^i\mid\tilde{\bx}_1,\tilde{\by}^i) &= \big[\nabla_{\bx_t^i}\log p_t^{\cM_{\by^i}}(\bx_t^i\mid\bx_1,\by^i)\big]Q.
\end{align*}
\end{thm}
Together, these results establish closed-form densities and score functions on CG constraint manifolds while preserving SE(3) symmetry, forming the basis for the physics-informed regularization introduced next.

\subsection{Physics-Informed Regularization}
Geometric consistency alone does not guarantee physical plausibility. To generate physically realistic backmapped structures, we regularize MRes-PIFM by aligning its learned manifold score with the force-field score induced by the restrained non-bonded energy landscape in Eq.~\eqref{eq:thermo_cons}. Since many MD datasets do not provide force or energy annotations, we develop both supervised and unsupervised physics-informed regularization objectives.

\subsubsection{Supervised Force-Field Alignment}
When force-field information is available, we encourage the learned flow to remain consistent with the underlying energy landscape. Because the manifold score in Eq.~\eqref{eq:manifold_score} depends on the unknown terminal state \(\bx_1\), by transforming \(\bx_t^i = (1-t)\bx_0^i+t\bx_1\) to
\begin{align*}
\bx_1&=\bx_t^i+(1-t)(\bx_1-\bx_0^i)=\bx_t^i+(1-t)\bv_t(\bx_t^i\mid \bx_1,\by^i),
\end{align*}
we estimate \(\bx_1\) using the predicted velocity field:
\begin{equation}\label{eq:x1_estimate}
\hat{\bx}_1^{\theta}
=
\bx_t^i
+
(1-t)P_i
\bv_t^{\theta}(\bx_t^i\mid \by^i,\cG).
\end{equation}
For brevity, we write \(\bv_t^\theta(\bx_t^i|\by^i,\mathcal G)\) as \(\bv_t^\theta(\bx_t^i|\by^i)\). Substituting Eq.~\eqref{eq:x1_estimate} into Eq.~\eqref{eq:manifold_score} gives the approximate manifold score
\begin{align}
    \nabla_{\bx_t^i}
    \log p_t^{\mathcal{M}_{\by^i}}(\bx_t^i\mid\by^i;\theta)
    \;\approx-\frac{1}{(1-t)\sigma_0^2}\Big(P_i\big(\bx_t^i-\phi(\by^i)\big)-t P_i\bv_t^{\theta}(\bx_t^i\mid\by^i)\Big),
    \label{eq:score_approx}
\end{align}
where the substitution avoids direct score matching, which becomes numerically unstable as \(t\to1\).

Imposing the thermodynamic consistency condition
\(\nabla_{\bx_t^i}\log p_t^{\mathcal{M}_{\by^i}}(\bx_t^i\mid\by^i;\theta)\approx -\nabla_{\bx_t^i}U(\bx_t^i\mid\by^i)/k_BT,\)
and solving Eq.~\eqref{eq:score_approx} for the velocity yields the force-induced target velocity \(\bv_t^{\mathrm{score}}(\bx_t^i|\by^i)\), which approximates the learned velocity \(\bv_t^\theta(\bx_t^i\mid\by^i)\):
\begin{equation*}
  P_i\bv_t^{\mathrm{score}}(\bx_t^i| \by^i)
  =\frac{1}{t}P_i\Big(\bx_t^i-\phi(\by^i)-\frac{c_t}{k_BT}\nabla_{\bx_t^i}U(\bx_t^i\mid\by^i)\Big),
\end{equation*}
where \(c_t=(1-t)\sigma_0^2\). We then define the force-field alignment loss
\begin{equation}
    \cL_{\mathrm{FF}}^i(\theta;t_\eta)
    =\big\|P_i\big(\bv_{t_\eta}^{\mathrm{score}}(\bx_1^i| \by^i)-\bv_{t_\eta}^{\theta}(\bx_1^i| \by^i)\big)\big\|,
    \label{eq.loss_FF}
\end{equation}
where \(t_\eta\sim\mathcal U[1-\eta,1]\) for a small \(\eta>0\). This loss aligns the learned velocity field with force-field directions on the constraint manifold, promoting physically consistent dynamics.

\subsubsection{Unsupervised Continuity Regularization}
When force-field information is unavailable, we enforce physical plausibility through the continuity equation, which expresses conservation of probability mass under the learned flow~\citep{lipmanFlowMatchingGenerative2023}.
For MRes-PIFM, the manifold density evolves according to the projected continuity equation
\[
\partial_tp^{\cM_{\by^i}}_t(\bx_t^i\mid \by^i)=-\text{div}\left(p_tP_i\bv_t\right)(\bx_t^i\mid \by^i),
\]
where \(\bv_t(\bx_t\mid \by^i)=\int \bv_t(\bx_t\mid \bx_1,\by^i)p_{1}(\bx_1,\by^i)d\bx_1\) is the marginal velocity field in the full space. This equation yields
\begin{align*}
    &\partial_t\log p_t^{\cM_{\by^i}}(\bx_t^i\mid \by^i)=-\text{div}(P_i\bv_t(\bx_t^i\mid \by^i))-\text{tr}\left[\bv_t(\bx_t^i\mid \by^i)^\top P_i\nabla_{\bx_t^i}\log p_t^{\cM_{\by^i}}(\bx_t^i\mid \by^i )\right].
\end{align*}
Therefore, we define the score-differentiation regularizer~\cite{lai2023fp} as
\begin{align}
    \cL_{\text{cont}}(\theta) = \big\|&\partial_t \log p_t^{\mathcal{M}_{\by^i}}(\bx_t^i|\by^i;\theta)-\nabla_{\bx_t^i}R^\theta(\bx_t^i,t|\by^i)\big\|,
    \label{eq.Loss_cont}
\end{align}
where \(\log p_t^{\mathcal{M}_{\by^i}}(\bx_t^i|\by^i;\theta)\) is estimated with Eq.~(\ref{eq:score_approx}) and \(R^\theta\)
is the differential residual induced by the learned velocity field
\begin{align*}
R^\theta
&=
-\mathrm{div}\!\left(
P_i\bv_t^\theta
\right)- \text{tr}\left[
\left(\bv_t^\theta\right)^\top
P_i
\nabla_{\bx_t^i}
\log p_t^{\mathcal M_{\by^i}}
(\bx_t^i\mid\by^i;\theta)
\right].
\end{align*}
Minimizing $\mathcal L_{\mathrm{cont}}$ encourages consistency between the learned dynamics and the probability flow, thereby reducing deviations from the target equilibrium distribution.

Combining Eqs.~(\ref{eq.loss_v}), (\ref{eq.loss_FF}), and (\ref{eq.Loss_cont}), the training objective for mapping \(M_i\) is
\begin{align*}
    \cL^i(\theta)&=\mathbb{E}_{t,t_\eta,(\bx_1,\by^i),\bx_t^i}\cL_v(\theta)+q_1 \cL_{\mathrm{FF}}^i(\theta;t_\eta)+q_2\cL_{\text{cont}}(\theta).
\end{align*}
When force-field annotations are unavailable, we set \(q_1=0\).

\subsection{Architecture}

We implement the velocity predictor using an Equivariant Graph Neural Network (EGNN)~\citep{satorrasEquivariantGraphNeural2021}.
For protein and DNA--protein systems, we initialize the model with the pretrained FlowBack checkpoints of \citet{jones2025flowback}, trained on 65,360 protein structures and 1,577 DNA--protein complexes from the Protein Data Bank using a flow-matching objective. More model architecture details are specified in Appendix~\ref{app:architecture}.

\section{Experiments}
\subsection{Benchmarks}
\subsubsection{Datasets}
We evaluate MRes-PIFM on both protein and DNA--protein molecular dynamics trajectories.
For proteins, we use the preprocessed D.E. Shaw (DES) dataset~\citep{lindorff-larsenHowFastFoldingProteins2011} and train/test splits from \citet{jones2023diamondback}. The training set contains four proteins with fewer than 50 residues (2JOF, 2WAV, CLN025, and NTL9), each with 8,000 frames.
Evaluation is performed on three held-out proteins (A3D, BBA, and PRB) with 2,000 frames each. We use 200 validation frames from the training split.
For DNA--protein complexes, we use two NAFlex trajectories from the BigNASim database~\citep{hospitalBIGNASimNoSQLDatabase2016}: NAFlex-2DGC (PDB: 2DGC, one 28-bp DNA and two 49-residue proteins) and NAFlex-1P71 (PDB: 1P71, one 19-bp DNA, a 93-residue protein and a 88-residue protein)~\citep{tarres-soleStructuralAnalysisCandida2023}. Both datasets have 5000 frames. We assess cross-complex generalization by training on one complex and testing on the other. In each direction, 50 frames from the target complex are used for validation, and the test set consists of 500 frames uniformly sampled from the remaining frames.

Because protein trajectory datasets lack force-field profiles, we apply only the unsupervised continuity regularization to the protein systems. Force field calculations of DNA--protein complexes are specified in Appendix~\ref{app:forcefield}.

\subsubsection{Baselines}
For protein backmapping, we compare against: \textbf{(1) DiAMoNDBack}~\citep{jones2023diamondback}, a diffusion-based model that reconstructs all-atom structures from \(C_{\alpha}\)-only inputs. We evaluate the publicly available DES-FT checkpoint, fine-tuned on a more complete DES dataset of 11 proteins. \textbf{(2) FlowBack}~\citep{jones2025flowback}, a flow-matching framework for protein and DNA--protein backmapping. We fine-tune FlowBack using the same training data as MRes-PIFM.
For DNA--protein backmapping, FlowBack is the only existing end-to-end learning baseline.

\subsubsection{Coarse-Graining Protocols}
Proteins are represented using a \(C_{\alpha}\) coarse-grained model, where each residue is reduced to its \(C_{\alpha}\) coordinate. Backmapping reconstructs all remaining heavy atoms while preserving the input \(C_{\alpha}\) trace. For DNA--protein complexes, proteins remain at \(C_{\alpha}\) resolution, whereas DNA is represented by the 3-site-per-nucleotide (3SPN) model~\citep{hinckleyExperimentallyinformedCoarsegrained3sitepernucleotide2013}, which maps DNA atoms to phosphate, sugar, and base beads by their centers of mass or geometry.

\subsubsection{Metrics}
For each trajectory containing \(K\) frames, we generate \(G=3\) independent samples per frame and report metrics averaged across all frames and samples. We evaluate backmapped structures using four metrics (see Appendix~\ref{app:metrics} for details): \textbf{(1) Bond quality score} (\(\uparrow\))~\citep{jones2023diamondback}.
The fraction of covalent bonds whose predicted lengths are within \(10\%\) of the reference. Scores range from \(0\) to \(1\). \textbf{(2) Clash score} (\%,\(\downarrow\))~\citep{jones2023diamondback}.
The percentage of residues involved in steric clashes, with \(0\%\) being optimal. For DNA--protein complexes, clashes are evaluated only for the protein component. \textbf{(3) RMSD} (nm, \(\downarrow\))~\citep{McGibbon2015MDTraj}.
The root-mean-square deviation from the all-atom reference structure, measuring overall reconstruction error. \textbf{(4) DNA base-pair F1} (\(\uparrow\))~\citep{wang3DStructureStability2025,kretschAssessmentNucleicAcid2026}. Measures recovery of Watson--Crick base pairs. Base pairs are identified in both reference and generated structures using the same geometry-based hydrogen-bond criterion. A predicted pair is counted as correct if the corresponding nucleotide pair exists in the reference structure.

\begin{table}[t]
\centering
\fontsize{9}{11}\selectfont
\resizebox{\linewidth}{!}{%
\begin{tabular}{llccccc}
\toprule
\textbf{Dataset} &
\textbf{Method} &
\textbf{Bond quality ($\uparrow$)} &
\textbf{Clash score (\%) ($\downarrow$)} &
\textbf{RMSD ($\downarrow$)} &
\textbf{DNA F1 ($\uparrow$)} &
\textbf{Infer time (ms/sample) ($\downarrow$)} \\
\midrule

\multirow{3}{*}{A3D}
& DiAMoNDBack
& $0.975 \pm 0.0$
& $0.565 \pm 0.011$
& $\mathbf{0.178 \pm 0.001}$
& --
& $326.34 \pm 2.24$ \\
& FlowBack
& $0.993 \pm 0.0$
& $0.134 \pm 0.021$
& $\mathbf{0.178 \pm 0.0}$
& --
& $45.18 \pm 0.07$ \\
& \textbf{MRes-PIFM}
& $\mathbf{0.996 \pm 0.0}$
& $\mathbf{0.036 \pm 0.007}$
& $0.177 \pm 0.0$
& --
& $46.76 \pm 2.65$ \\
\midrule

\multirow{3}{*}{BBA}
& DiAMoNDBack
& $0.955 \pm 0.0$
& $0.701 \pm 0.014$
& $\mathbf{0.217 \pm 0.001}$
& --
& $88.97 \pm 1.45$ \\
& FlowBack
& $0.985 \pm 0.0$
& $0.229 \pm 0.010$
& $0.234 \pm 0.001$
& --
& $16.32 \pm 0.07$ \\
& \textbf{MRes-PIFM}
& $\mathbf{0.994 \pm 0.0}$
& $\mathbf{0.052 \pm 0.010}$
& $0.232 \pm 0.001$
& --
& $16.14 \pm 0.0$ \\
\midrule

\multirow{3}{*}{PRB}
& DiAMoNDBack
& $0.982 \pm 0.0$
& $0.159 \pm 0.007$
& $0.154 \pm 0.0$
& --
& $174.57 \pm 0.08$ \\
& FlowBack
& $0.998 \pm 0.0$
& $0.030 \pm 0.002$
& $\mathbf{0.153 \pm 0.0}$
& --
& $25.68 \pm 0.06$ \\
& \textbf{MRes-PIFM}
& $\mathbf{0.999 \pm 0.0}$
& $\mathbf{0.013 \pm 0.006}$
& $\mathbf{0.153 \pm 0.0}$
& --
& $25.29 \pm 0.04$ \\
\midrule

\multirow{2}{*}{1P71}
& FlowBack
& $0.967 \pm 0.0$
& $0.002 \pm 0.002$
& $0.152 \pm 0.0$
& $0.589 \pm 0.003$
& $285.52\pm 0.12$ \\
& \textbf{MRes-PIFM}
& $\mathbf{0.968 \pm 0.0}$
& $\mathbf{0.001 \pm 0.002}$
& $\mathbf{0.149 \pm 0.0}$
& $\mathbf{0.672 \pm 0.005}$
& $267.29 \pm 0.09$ \\
\midrule

\multirow{2}{*}{2DGC}
& FlowBack
& $0.985 \pm 0.0$
& $0.006 \pm 0.002$
& $0.151 \pm 0.0$
& $0.741 \pm 0.002$
& $177.17\pm 0.0$ \\
& \textbf{MRes-PIFM}
& $\mathbf{0.989 \pm 0.0}$
& $\mathbf{0.0 \pm 0.0}$
& $\mathbf{0.151 \pm 0.0}$
& $\mathbf{0.803 \pm 0.0}$
& $159.9\pm 0.1$ \\
\bottomrule
\end{tabular}%
}
\caption{Performance comparison across datasets. Best results are shown in bold. Standard deviations below $0.0005$ are shown as $0.0$.}
\label{tab:benchmark}
\end{table}

\subsubsection{Results}
Table~\ref{tab:benchmark} shows that MRes-PIFM consistently improves physically meaningful reconstruction metrics across all benchmarks. The largest gains are observed in clash score. Compared with FlowBack, MRes-PIFM substantially reduces steric clashes on every dataset and achieves zero clashes on 2DGC, indicating improved physical plausibility. MRes-PIFM also significantly improves DNA base-pair reconstruction, increasing DNA F1 from \(0.589\) to \(0.672\) on 1P71 and from \(0.741\) to \(0.803\) on 2DGC. Because Watson--Crick pairing depends on precise donor--acceptor distances and orientations that are not explicitly encoded in the 3SPN representation, these gains indicate recovery of chemically meaningful geometry beyond coordinate reconstruction.

Improvements in bond quality are smaller because existing methods already operate near saturation. Even modest gains are important because bond distortions incur some of the strongest force-field penalties. For example, on BBA, MRes-PIFM increases bond quality from \(0.985\) to \(0.994\).

These results are consistent with the design of MRes-PIFM. By restricting velocities to the null space of the coarse-grained mapping, the model focuses on unresolved atomistic degrees of freedom.
The force-alignment and continuity regularizers further guide generation toward statistically consistent and physically plausible structures.

\begin{table}[t]
\centering
\fontsize{9}{10}\selectfont
\begin{tabular}{llcc}
\toprule
\textbf{CG} & \textbf{Training} & \textbf{Bond quality} ($\uparrow$) & \textbf{RMSD} ($\downarrow$) \\
\midrule
\multirow{3}{*}{\(C_\alpha\)}
  & w/ 25\% \(C_\alpha\) & $0.996 \pm 0.0$ & $0.162 \pm 0.001$ \\
  & w/ 10\% \(C_\alpha\) & $0.988 \pm 0.0$ & $0.171 \pm 0.001$ \\
  & w/o \(C_\alpha\)     & $0.784 \pm 0.001$ & $0.225 \pm 0.0$ \\
\midrule
\multirow{3}{*}{\(C_\alpha\)+COM}
  & w/ 25\% \(C_\alpha\) & $0.993 \pm 0.0$ & $0.071 \pm 0.0$ \\
  & w/ 10\% \(C_\alpha\) & $0.995 \pm 0.0$ & $0.070 \pm 0.001$ \\
  & w/o \(C_\alpha\)     & $0.996 \pm 0.0$ & $0.069 \pm 0.0$ \\
\bottomrule
\end{tabular}
\vspace{0.05in}
\caption{Multi-resolution adaptation on PRB. A \(C_\alpha\)-pretrained model is fine-tuned on \(C_\alpha\)+COM data with varying fractions of replayed \(C_\alpha\) samples and evaluated on both resolutions.}
\label{tab:prb_replay}
\end{table}

\subsection{Multi-Resolution Adaptation}
We next test whether a \(C_\alpha\)-pretrained backmapping model can adapt to a different
CG representation (\(C_\alpha\)+side-chain COM) without losing its original capability---the
central hypothesis of our framework, that multiple resolutions share one atomistic generator. From
a \(C_\alpha\)-pretrained checkpoint, we fine-tune on the \(C_\alpha\)+COM backmapping task,
with \(0\%\), \(10\%\), or \(25\%\) of training examples replayed from the \(C_\alpha\) backmapping task,
and evaluate at both resolutions (Table~\ref{tab:prb_replay}); see Appendix~\ref{app:transfer} for additional results.

Adaptation to the new resolution is largely insensitive to replay: \(C_\alpha\)+COM performance remains nearly unchanged across all settings. In contrast, retention of the original \(C_\alpha\) capability strongly depends on replay. Without replay, bond quality drops to \(0.784\). This is expected: the COM directly fixes each side chain relative to the backbone, which the \(C_\alpha\)-only task must infer. Without replay, fine-tuning never exercises that inference, so the model degrades. A small amount of replay
reverses this: \(10\%\) replay restores most of the performance (\(0.988\)) and \(25\%\) replay restores bond quality to \(0.996\).
Because a single generator is near-optimal at both resolutions at \(25\%\) replay, the two resolutions do not compete for model capacity. More broadly, they support the multi-resolution design of MRes-PIFM: resolution-specific information is encoded through the CG mapping, while the atomistic generator remains reusable.

\subsection{Ablation Study of Physics-Informed Regularization}
\label{sec:ablation_physics}

\begin{table}[t]
\centering
\fontsize{9}{11}\selectfont
\begin{tabular}{lccc}
\toprule
\textbf{Method} & \textbf{Bond quality} & \textbf{DNA F1} & \textbf{RMSD} \\
\midrule
Base
& $0.963 \pm 0.0$
& $0.663 \pm 0.001$
& $0.151 \pm 0.0$ \\
+ Score
& $\mathbf{0.969 \pm 0.0}$
& $0.671 \pm 0.003$
& $0.150 \pm 0.0$ \\
+ Continuity
& $0.967 \pm 0.0$
& $\mathbf{0.673 \pm 0.01}$
& $\mathbf{0.149 \pm 0.0}$ \\
\bottomrule
\end{tabular}
\vspace{0.05in}
\caption{Ablation of physics-informed regularization on 1P71.}
\label{tab:physics_ablation}
\end{table}
We evaluate the contributions of the supervised score-alignment loss and the unsupervised continuity regularization on the DNA--protein complex 1P71. Each regularizer is compared against the base multi-resolution flow-matching model.
Table~\ref{tab:physics_ablation} shows that both regularizers improve reconstruction quality, but in different ways. The score-alignment loss provides the largest improvement in bond quality, consistent with its role in encouraging energetic alignment.
In contrast, the continuity regularizer achieves the best DNA base-pair recovery (DNA F1: \(0.663 \rightarrow 0.673\)), consistent with its effect of producing more consistent integration trajectories. Since base pairing is governed by hydrogen-bond interactions, it particularly benefits from this consistency.

\section{Conclusion}
We introduced MRes-PIFM, a multi-resolution physics-informed flow-matching framework for molecular backmapping.
Across protein and DNA--protein benchmarks, MRes-PIFM consistently improved reconstruction quality.
Multi-resolution adaptation experiments showed that a shared atomistic generator can be efficiently transferred across CG protocols.
Ablation studies further demonstrated that both regularizers provide complementary gains in physical plausibility. Overall, MRes-PIFM provides an accurate, flexible, and physically grounded framework for multi-resolution molecular backmapping.

\section*{Acknowledgments}
This work was supported by the National Science Foundation (NSF CAREER Grant CMMI-2442970), the National Institute of Standards and Technology (Grants 70NANB24H293, 70NANB17H002, 70NANB21H086), and the National Institutes of Health (NIH Grant R35GM153502-02). Work at the Center for Theoretical Biological Physics was supported by the NSF (Grants PHY-2019745 and PHY-2607619).

We also gratefully acknowledge the computing resources provided by Northeastern University’s Explorer cluster and the assistance of the Northeastern University Research Computing staff.
The authors acknowledge the MGHPCC AI Computing Resource (AICR), with support from the Commonwealth of Massachusetts and the AICR participating institutions, for providing AI and high-performance computing resources used in the results reported in this publication.

\bibliography{aaai2027,example_paper}
\clearpage

\begin{appendices}

\section{Theoretical Results}
\label{app:theory}
For notational simplicity, we omit the dependence on \(\mathcal G\) throughout.

\begin{restatement}{Lemma~\ref{lem:density}}{Manifold Density}
Assuming that \(M_i\) has full row rank, let \(U_i\) be an orthonormal basis of \(\mathrm{Null}(M_i)\) such that $U_iU_i^\top=P_i$.  
For the MRes-PIFM trajectory on the constraint manifold \(\mathcal M_{\by^i}\), the conditional density of \(\bx_t^i\) with respect to the manifold volume measure is
\[
p_t^{\mathcal{M}_{\by^i}}(\bx_t^i\mid \bx_1,\by^i)
=
\frac{1}{(1-t)^{3(n-N_i)}}
p_{\epsilon_{n-N_i}}
\!\left(
U_i^\top
\left(
\frac{\bx_t^i-t\bx_1}{1-t}
-\phi(\by^i)
\right)
\,\middle|\,
\bx_1,\by^i
\right),
\]
for all $t\in[0,1)$.
\end{restatement}

\begin{proof}
   The initial state \(\bx_0^i \sim  \mathcal{N}\left(M_i^\dagger \by^i+P_i\phi(\by^i;\cG),P_i\sigma_0^2 I\right)\) can be represented as
    \begin{equation}
\label{eq:x_0_noise}
\bx_0^i
= M_i^\dagger\by^i+P_i\bar{\bx}_0^i=
M_i^\dagger\by^i
+
P_i\phi(\by^i;\mathcal{G})+U_i\epsilon_{n-N_i},
\end{equation}
where  \(\epsilon_{n-N_i}\in \R^{(n-N_i)\times 3}\) consists of i.i.d Gaussian noise with expectation 0 and variance \(\sigma_0^2\). Since $U_iU_i^\top=P_i$, $U_i^\top U_i=I_{n-N_i}$ and \(\bx_t^i = (1-t)\bx_0^i+t\bx_1\), the flow can be written as
\begin{equation}\label{eq:flow}
    \bx_t^i = (1-t)\left[ M_i^\dagger\by^i+P_i\phi(\by^i)+U_i\epsilon_{n-N_i}\right]+t\bx_1.
\end{equation}

Define
\begin{equation}
\Psi(\epsilon_{n-N_i})
=
M_i^\dagger\by^i 
+
P_i\phi(\by^i)
+
U_i\epsilon_{n-N_i} =\bx_0^i.
\label{eq.mid1}
\end{equation}
Since \(U_i\) is an orthonormal basis of \(\mathrm{Null}(M_i)\), 
the affine map  \(\Psi\) is a bijection from
\(\mathbb R^{(n-N_i)\times 3}\) onto \(\mathcal M_{\by^i}\). 
Multiplying Eq.~\eqref{eq.mid1} by \(U_i^\top\) and using
\(U_i^\top M_i^\dagger=0\),
\(U_i^\top P_i=U_i^\top\),
and \(U_i^\top U_i=I_{n-N_i}\),
we obtain
\begin{equation}
U_i^\top\Psi(\epsilon_{n-N_i})=U_i^\top\phi(\by^i)+\epsilon_{n-N_i}.
\label{eq.mid2}
\end{equation}
Therefore, by combining (\ref{eq.mid1}) and (\ref{eq.mid2}), the inverse map is
\[
\epsilon_{n-N_i} = \Psi^{-1}(\bx_0^i) = U_i^\top\bigl(\bx_0^i - \phi(\by^i)\bigr).
\] 

Next, we compute the induced volume form on \(\mathcal M_{\by^i}\):
 \begin{align*}
     d\sigma_{\cM_{\by^i}}(\bx_0^i)& = d\sigma_{\cM_{\by^i}}(M^\dagger_i \by^i+P_i\phi(\by^i)+U_i\epsilon_{n-N_i})\\
     &=\sqrt{|\text{det}(J_{\bx_0^i}(\epsilon_{n-N_i})^\top J_{\bx_0^i}(\epsilon_{n-N_i}))|}d\epsilon_{n-N_i}\\
    &=\sqrt{|\text{det}U^\top_i U_i|}d\epsilon_{n-N_i}=d\epsilon_{n-N_i}.
 \end{align*}
 Hence, the manifold volume measure coincides with the Euclidean measure in the
\(\epsilon_{n-N_i}\)-coordinates.

For any measurable set \(B\subseteq\mathcal M_{\by^i}\),
\begin{align*}
    \pr{}{\bx_0^i\in B\mid \bx_1,\by^i}
    &=\pr{}{\epsilon_{n-N_i}\in \Psi^{-1}(B)\mid \bx_1,\by^i}\\
    &=\int_{\Psi^{-1}(B)} p_{\epsilon_{n-N_i}}\bigl(\epsilon_{n-N_i}\mid \bx_1,\by^i\bigr)\,
        d\epsilon_{n-N_i}\\
    &=\int_{B} p_{\epsilon_{n-N_i}}\Bigl(U_i^\top\bigl(\bx_0^i-\phi(\by^i)\bigr)\,\Big|\, \bx_1,\by^i\Bigr)\,
        d\sigma_{\cM_{\by^i}}(\bx_0^i),
\end{align*}
where the last step follows from the change of variables $\epsilon_{n-N_i} = \Psi^{-1}(\bx_0^i)$
together with the volume-form identity
$d\sigma_{\cM_{\by^i}} = d\epsilon_{n-N_i}$ established above.
Therefore,
\[
p^{\cM_{\by^i}}_0(\bx_0^i\mid \bx_1,\by^i)
= p_{\epsilon_{n-N_i}}\Bigl(U_i^\top\bigl(\bx_0^i-\phi(\by^i)\bigr)\,\Big|\, \bx_1,\by^i\Bigr).
\]

Since $M_i\bx_1 = \by^i$, the interpolation
$\bx_t^i = (1-t)\bx_0^i + t\bx_1$ remains on \(\mathcal M_{\by^i}\). Using Eq.~\eqref{eq:flow},
\begin{align*}
\epsilon_t
&:= \Psi^{-1}(\bx_t^i)
= U_i^\top\bigl(\bx_t^i - \phi(\by^i)\bigr)\\
& = U_i^\top\left((1-t)(M_i^\dagger \by^i+P_i\phi(\by^i)+U_i\epsilon_{n-N_i})+t\bx_1-\phi(\by^i)\right)\\
&\stackrel{(\star)}{=}(1-t)(U_i^\top\phi(\by^i)+\epsilon_{n-N_i})+tU_i^\top \bx_1-U_i^\top\phi(\by^i)\\
&=(1-t)\,\epsilon_{n-N_i} + t\,U_i^\top\bigl(\bx_1 - \phi(\by^i)\bigr),
\end{align*}
where Step~($\star$) holds by applying $U_i^\top U_i=I_{n-N_i}$, $U_i^\top M_i^\dagger M_i = 0$, and $U_i^\top P_i = U_i ^\top$.

For fixed $\bx_1$ and $t\in[0,1)$, this is an invertible affine map
$\epsilon_{n-N_i}\mapsto\epsilon_t$ on $\R^{(n-N_i)\times 3}$ that scales each of the
$3(n-N_i)$ coordinates by $(1-t)$.  Its inverse is
$\epsilon_{n-N_i} = \frac{1}{1-t}\bigl(\epsilon_t - t\,U_i^\top(\bx_1-\phi(\by^i))\bigr)$,
with Jacobian determinant $(1-t)^{-3(n-N_i)}$.
Applying the change-of-variables formula yields
\[
p(\epsilon_t \mid \bx_1,\by^i)
= \frac{1}{(1-t)^{3(n-N_i)}}\,
p_{\epsilon_{n-N_i}}\!\left(
\frac{\epsilon_t - t\,U_i^\top(\bx_1-\phi(\by^i))}{1-t}
\,\middle|\, \bx_1,\by^i\right).
\]
Finally, substituting
\(\epsilon_t=U_i^\top(\bx_t^i-\phi(\by^i))\) gives
\[
\frac{\epsilon_t - t\,U_i^\top(\bx_1-\phi(\by^i))}{1-t}
= U_i^\top\!\left(\frac{\bx_t^i - t\bx_1}{1-t} - \phi(\by^i)\right),
\]
and therefore
\begin{equation}
    p_t^{\cM_{\by^i}}(\bx_t^i\mid \bx_1,\by^i)
    =\frac{1}{(1-t)^{3(n-N_i)}}\,
    p_{\epsilon_{n-N_i}}\!\left(U_i^\top\!\left(\frac{\bx_t^i-t\bx_1}{1-t}-\phi(\by^i)\right)
    \,\middle|\, \bx_1,\by^i\right).
    \label{eq.Lemma1}
\end{equation}

\end{proof}

\begin{restatement}{Proposition~\ref{prop:score}}{Manifold Score}
Under the assumptions of Lemma~\ref{lem:density}, the corresponding manifold score is
\begin{align}\tag{\ref*{eq:manifold_score}}
    \nabla_{\bx_t^i}
    \log p_t^{\mathcal{M}_{\by^i}}(\bx_t^i\mid \bx_1,\by^i)
    =
    -\frac{1}{(1-t)\sigma_0^2}
    U_iU_i^\top
    \left(
    \frac{\bx_t^i-t\bx_1}{1-t}
    -\phi(\by^i)
    \right).
\end{align}

\end{restatement}
\begin{proof}
By Lemma~\ref{lem:density}, for $t\in[0,1)$, we can rewrite Eq.~(\ref{eq.Lemma1}) as
\begin{equation*}
    p_t^{\cM_{\by^i}}(\bx_t^i\mid \bx_1,\by^i)
    =\frac{1}{(1-t)^{3(n-N_i)}}\,
    p_{\epsilon_{n-N_i}}\!\left(U_i^\top \bz_t
    \,\middle|\, \bx_1,\by^i\right),
    \qquad
    \bz_t := \frac{\bx_t^i-t\bx_1}{1-t}-\phi(\by^i).
\end{equation*}
Since the entries of $\epsilon_{n-N_i}\in\R^{(n-N_i)\times 3}$ are i.i.d.\
$\mathcal{N}(0,\sigma_0^2)$ and independent of $(\bx_1,\by^i)$, its conditional density is
\begin{equation*}
    p_{\epsilon_{n-N_i}}(\bm{\epsilon}\mid\bx_1,\by^i)
    = \frac{1}{(2\pi\sigma_0^2)^{3(n-N_i)/2}}
    \exp\!\left(-\frac{\|\bm{\epsilon}\|_F^2}{2\sigma_0^2}\right),
\end{equation*}
where $\|\cdot\|_F$ denotes the Frobenius norm. Substituting
$\bm{\epsilon}=U_i^\top\bz_t$ and taking logarithms yields
\begin{equation*}
    \log p_t^{\cM_{\by^i}}(\bx_t^i\mid \bx_1,\by^i)
    = C(t)
    -\frac{1}{2\sigma_0^2}
    \bigl\|U_i^\top \bz_t\bigr\|_F^2,
\end{equation*}
where $C(t) := -3(n-N_i)\log(1-t)-\tfrac{3(n-N_i)}{2}\log(2\pi\sigma_0^2)$
collects all terms that are independent of $\bx_t^i$.

Define $g(\bx_t^i) := \tfrac{1}{2}\|U_i^\top \bz_t\|_F^2
= \tfrac{1}{2}\,\mathrm{tr}\!\left(\bz_t^\top U_iU_i^\top \bz_t\right)$.
Because $\bz_t$ depends affinely on $\bx_t^i$,
we have
$\partial \bz_t / \partial \bx_t^i = \tfrac{1}{1-t}\, I$.
Applying the chain rule gives
\begin{equation*}
    \nabla_{\bx_t^i}\, g
    = \frac{1}{1-t}\, U_iU_i^\top \bz_t,
\end{equation*}
where we have used the idempotence of the orthogonal projector
$U_iU_i^\top$, namely
$
    (U_iU_i^\top)^2
    =
    U_iU_i^\top,
$
which follows from $U_i^\top U_i = I_{n-N_i}$.
Consequently,
\begin{align*}
    \nabla_{\bx_t^i}
    \log p_t^{\cM_{\by^i}}(\bx_t^i\mid \bx_1,\by^i)
    &= -\frac{1}{\sigma_0^2}\,\nabla_{\bx_t^i}\, g
    = -\frac{1}{(1-t)\sigma_0^2}\,
    U_iU_i^\top
    \left(
    \frac{\bx_t^i-t\bx_1}{1-t}
    -\phi(\by^i)
    \right),
\end{align*}
which is precisely \eqref{eq:manifold_score}. 
\end{proof}

\begin{restatement}{Theorem~\ref{thm:se3_equivariance}}{SE(3)-Equivariance}
For any rigid transformation \((Q,\bg)\in\mathrm{SE}(3)\), write
\(\tilde{\bz}=\bz Q+\bg\) for \(\bz\in\{\bx_t^i,\bx_1,\by^i\}\), where addition of \(\bg\) is row-wise.
Then the manifold density is invariant and the manifold score is equivariant:
\begin{align*}
p_t^{\cM_{\tilde{\by}^i}}(\tilde{\bx}_t^i\mid\tilde{\bx}_1,\tilde{\by}^i)
&= p_t^{\cM_{\by^i}}(\bx_t^i\mid\bx_1,\by^i),\\
\nabla_{\tilde{\bx}_t^i}\log p_t^{\cM_{\tilde{\by}^i}}(\tilde{\bx}_t^i\mid\tilde{\bx}_1,\tilde{\by}^i)
&= \big[\nabla_{\bx_t^i}\log p_t^{\cM_{\by^i}}(\bx_t^i\mid\bx_1,\by^i)\big]Q.
\end{align*}
\end{restatement}
\begin{proof}
Throughout the proof, let
$
T(\bx):=\bx Q+\mathbf{1}_n g^\top$ for $
\bx\in\R^{n\times 3}
$
denote the action of $(Q,g)\in\mathrm{SE}(3)$, and analogously on
$\R^{N_i\times 3}$. We repeatedly use the fact that the rows of $M_i$
sum to one,
$
M_i\mathbf{1}_n=\mathbf{1}_{N_i},
$
where $\mathbf{1}_n$ denotes the all-ones vector of length $n$.

Since $M_i(\bx Q+g) = (M_i\bx)Q + g$~\citep{wang_generative_2022},
the mapping $T$ is a Euclidean isometry of $\R^{n\times 3}$ carrying
$\cM_{\by^i}$ bijectively onto $\cM_{\by^iQ+g}$. In particular,
$\bx_1Q+g\in\cM_{\by^iQ+g}$. Moreover, both manifolds share the same CG
matrix $M_i$ and consequently share the same null
space, the same orthonormal basis $U_i$, and the same dimension
$3(n-N_i)$. Since $T$ is an isometry, it preserves the induced
surface measure, $T_\#\sigma_{\cM_{\by^i}} = \sigma_{\cM_{\by^iQ+g}}$, so the densities appearing below are defined with respect to compatible
reference measures.

\textbf{A. Invariance of the density.}
Define
\[
\bz_t := \frac{\bx_t^i - t\bx_1}{1-t} - \phi(\by^i),
\qquad
\bz_t' := \frac{(\bx_t^iQ+g) - t(\bx_1Q+g)}{1-t} - \phi(\by^iQ+g).
\]
Using $(\bx_t^iQ+g) - t(\bx_1Q+g)
= (\bx_t^i - t\bx_1)Q + (1-t)g$ together with the SE(3)-equivariance of $\phi$, we obtain
\begin{align*}
\bz_t'
&= \frac{\bx_t^i - t\bx_1}{1-t}\,Q + g
   - \bigl(\phi(\by^i)Q + g\bigr)
= \bz_t\, Q.
\end{align*}
Hence the translational component cancels, and only the rotation acts on
the noise coordinates.

Because the isotropic Gaussian distribution is invariant under
rotations~\citep{xu_geodiff_2021}, we have
$p_{\epsilon_{n-N_i}}(AQ) = p_{\epsilon_{n-N_i}}(A)$ for any
$A\in\R^{(n-N_i)\times 3}$ and $Q\in\mathrm{SO}(3)$.

Applying Lemma~\ref{lem:density} on $\cM_{\by^iQ+g}$, yields
\begin{align*}
p_t^{\cM_{\by^iQ+g}}\bigl(\bx_t^iQ+g\mid \bx_1Q+ g,\by^iQ+g\bigr)
&= \frac{1}{(1-t)^{3(n-N_i)}}\,
   p_{\epsilon_{n-N_i}}\bigl(U_i^\top \bz_t' \mid \bx_1Q+g,\by^iQ+g\bigr)\\
&= \frac{1}{(1-t)^{3(n-N_i)}}\,
   p_{\epsilon_{n-N_i}}\bigl(U_i^\top \bz_t\, Q\bigr) \\
&= \frac{1}{(1-t)^{3(n-N_i)}}\,
   p_{\epsilon_{n-N_i}}\bigl(U_i^\top \bz_t\bigr)\\
&= p_t^{\cM_{\by^i}}\bigl(\bx_t^i\mid \bx_1,\by^i\bigr),
\end{align*}
where the last equality follows from Lemma~\ref{lem:density} and the
fact that $\epsilon_{n-N_i}$ is independent of the conditioning
variables.

\textbf{B. Equivariance of the score.}
Fix $(\bx_1,\by^i)$ and define
$F(\bx) := \log p_t^{\cM_{\by^i}}(\bx\mid\bx_1,\by^i)$ and
$G(\bx) := \log p_t^{\cM_{\by^iQ+g}}(\bx\mid\bx_1Q+g,\by^iQ+g)$.
Part A implies that $F(\bx) = G(\bx Q + \mathbf{1}_n g^\top)$ for all
$\bx$. 
Differentiating both sides with respect to $\bx$: for any
perturbation $\bm{\delta}\in\R^{n\times 3}$, we obtain
\[
\langle \nabla_{\bx} F(\bx), \bm{\delta}\rangle
= \langle \nabla_{\bx Q+g} G(\bx Q+g)\,Q^\top,\, \bm{\delta}\rangle,
\]
so $\nabla_{\bx} F(\bx) = \nabla_{\bx Q+g} G(\bx Q + g)\,Q^\top$, and since
$Q^\top = Q^{-1}$, we have
\[
\nabla_{\bx_t^iQ+g}\,
\log p_t^{\cM_{\by^iQ+g}}\bigl(\bx_t^iQ+g\mid \bx_1Q+g,\by^iQ+g\bigr)
=
\Bigl[\nabla_{\bx_t^i}
\log p_t^{\cM_{\by^i}}\bigl(\bx_t^i\mid \bx_1,\by^i\bigr)\Bigr]\,Q .
\]
\end{proof}

\section{Model Architecture and Hyperparameters}
\label{app:architecture}
We adopt the equivariant graph neural network (EGNN) architecture used in
FlowBack~\citep{jones2025flowback}, which builds upon the E($n$)-equivariant
framework introduced by \citet{satorrasEquivariantGraphNeural2021}.
EGNN is equivariant to translations, rotations, reflections, and node permutations. Residue type, atom type, and flow time are encoded as node features, while edge features are
encoded using Fourier representations. To further improve robustness and
generalization, random rotations are applied during training.

Node features are constructed by summing a trainable atom-type embedding $E_a(a)$ and a
trainable residue/bead-type embedding $E_r(r)$ component-wise, and then adding the scalar
flow time to feature dimension:
\[
\mathbf{h} = E_a(a) + E_r(r) + t .
\]
Both embedding layers produce $32$-dimensional feature vectors. For the
protein-only setting, the one-hot encodings have dimensions $37$ for atom
types and $20$ for residue types.
For the DNA--protein setting, these
dimensions are changed to $24$ and $68$, respectively.
The model consists of 6 message-passing layers with hidden dimension $32$. Graph edges connect each node to its $15$ nearest neighbors in Euclidean space. Edge features are formed by concatenating the incident node features, a Fourier encoding $f_x$ of
the interatomic distance, and a Fourier encoding $f_s$ of the relative
sequence index. Both encodings use $n=4$ frequencies, and the decay constant is $d=10$.

For protein model training, each batch consists of approximatly 60,000 atoms, the learning rate is $3\times10^{-3}$, and training is performed for
150 epochs. For DNA-protein complex models, the batch size is 28 structures for 2DGC training and 12 structures for 1P71 training. For both DNA--protein
models, the initial noise level is set to \(\sigma_0=0.003\) and training is
performed for 60 epochs. All training and evaluation experiments are conducted
on four NVIDIA H100 GPUs. Model selection is based on the bond quality score,
with the checkpoint achieving the best bond quality retained for testing.

\section{MRes-PIFM Training and Inference Algorithm}
\label{app:algorithm}
The training and inference procedures of MRes-PIFM are summarized in Algorithm~\ref{alg:train_sample}.
\begin{algorithm}[H]
\caption{Training and Inference of MRes-PIFM}
\label{alg:train_sample}
\begin{algorithmic}[1]
\Require Dataset \(\mathcal{D}=\{(\cG_m,\{\bx_{1,\ell}^m\}_{\ell=1}^{L_m})\}_{m=1}^M\), mapping set \(\{\psi(\cG_m)\}_{m=1}^M\), broadcasting map \(\phi\), noise level \(\sigma_0\), and loss weights \((q_1,q_2)\)
\State \textbf{Training:}
\While{not converged}
    \State Sample $(\cG,\bx_1)\sim\mathcal{D}$, $M\sim\psi(\cG)$, $t\sim\mathcal{U}[0,1]$, and $t_\eta\sim\mathcal{U}[1-\eta,1]$

    \State Set \(\by=M\bx_{1}\), and sample i.i.d noise \(\epsilon\) with expectation 0 and variance \(\sigma^2_0\)
    \State Construct $\bx_0$ using Eq.~\eqref{eq:x_0}
    \State Generate flow \(\bx_{t}\) using \(\bx_t = (1-t)\bx_0+t\bx_1\)

    \State Update \(\theta\) by minimizing \(\cL(\theta)\)
\EndWhile

\State \textbf{Inference:}
\State Given \((\by^i,M_i,\cG)\), initialize \(\hat{\bx}_0^{i}\) using Eq.~\eqref{eq:x_0}
\For{\(h=0,\ldots,H-1\)}
    \State Set $t_h=h/H$ and $\Delta t=1/H$
    \State Update $
    \hat{\bx}_{t_{h+1}}^{i}
    =
    \hat{\bx}_{t_h}^{i}
    +
    \Delta t
    P_i
    \bv_{t_h}^{\theta}
    \left(
    \hat{\bx}_{t_h}^{i}
    \mid
    \phi(\by^{i};\cG),\cG
    \right).
    $
\EndFor
\State \textbf{return} \(\hat{\bx}_1^i\)
\end{algorithmic}
\end{algorithm}

\section{Transferability Across Resolutions}
\label{app:transfer}
\begin{figure}[t]
    \centering
    \includegraphics[width=.5\linewidth]{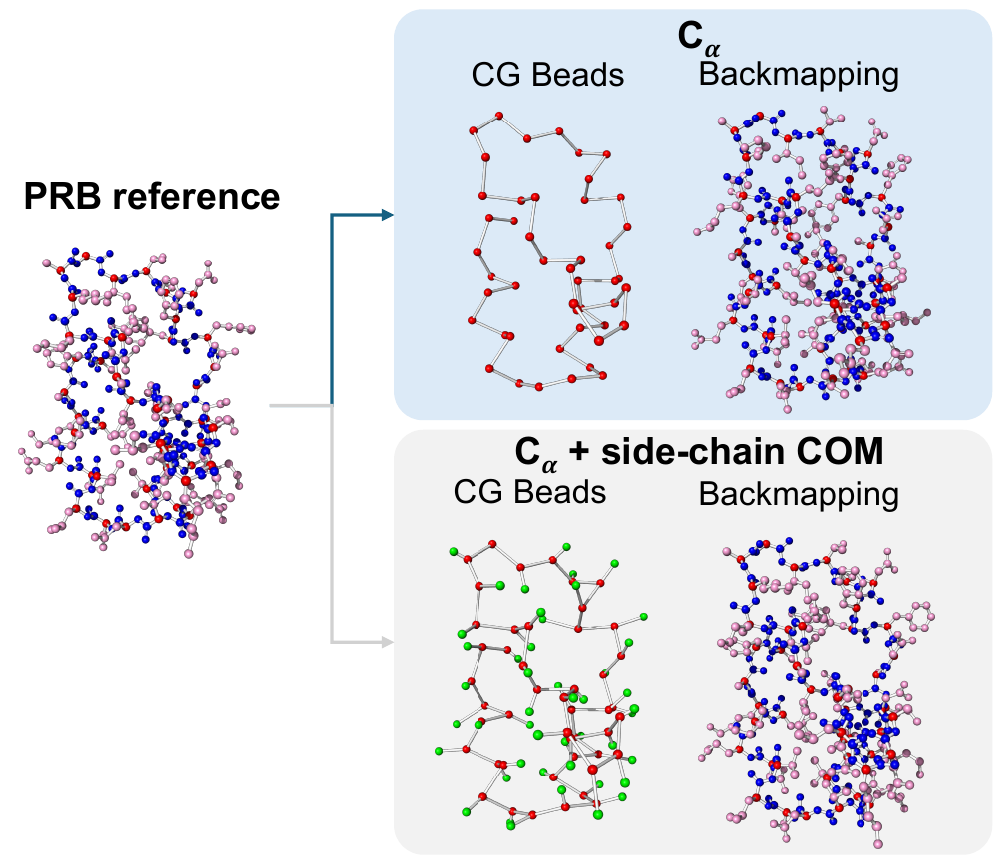}
    \caption{Illustration of multi-resolution backmapping (rendered by pymol). The model is trained with 25\% \(C_\alpha\) data and 75\% \(C_\alpha\)+side-chain COM data. Red, green, blue, and pink spheres denote \(C_\alpha\) atoms, side-chain COM beads, backbone heavy atoms, and side-chain heavy atoms, respectively.}
    \label{fig:multi}
\end{figure}

Starting from a pretrained \(C_\alpha\) checkpoint, we fine-tune the model on the \(C_\alpha\)+COM backmapping task while replaying \(0\%\), \(10\%\), or \(25\%\) of the original \(C_\alpha\) training examples, and evaluate performance at both resolutions. Quantitative results are reported in Table~\ref{tab:results}, and representative backmapped structures are shown in Figure~\ref{fig:multi}. 
On the target \(C_\alpha\)+COM task, all three replay configurations achieve comparable performance across A3D, BBA, and PRB, indicating that knowledge learned at the \(C_\alpha\) resolution transfers effectively to the higher-resolution \(C_\alpha\)+COM representation. In contrast, fine-tuning without replay results in substantial forgetting of the original \(C_\alpha\) task. This effect is largely mitigated by replaying a small fraction of \(C_\alpha\) training examples. Specifically, \(10\%\) replay restores the \(C_\alpha\) bond fraction to 0.96--0.99 across all datasets, while \(25\%\) replay nearly recovers the original performance (0.987--0.996). Overall, these results demonstrate strong cross-resolution transferability and show that replay is an effective strategy for mitigating catastrophic forgetting.

\begin{table}[htbp]
\centering
\begin{tabular}{llcccc}
\toprule
& & \multicolumn{2}{c}{\(C_\alpha\)} & \multicolumn{2}{c}{\(C_\alpha\)+COM} \\
\cmidrule(lr){3-4} \cmidrule(lr){5-6}
& & Bond Fraction & RMSD & Bond Fraction & RMSD \\
\midrule
\multirow{3}{*}{A3D} 
 & w 25\% \(C_\alpha\) training  & $0.987 \pm 0.000$ & $0.198 \pm 0.000$ & $0.975 \pm 0.000$ & $0.079 \pm 0.000$ \\
 & w 10\% \(C_\alpha\) training  & $0.973 \pm 0.000$ & $0.205 \pm 0.000$ & $0.977 \pm 0.000$ & $0.079 \pm 0.000$ \\
 & w/o \(C_\alpha\) training     & $0.732 \pm 0.001$ & $0.269 \pm 0.000$ & $0.987 \pm 0.000$ & $0.075 \pm 0.000$ \\
\midrule
\multirow{3}{*}{BBA} 
 & w 25\% \(C_\alpha\) training  & $0.987 \pm 0.000$ & $0.260 \pm 0.001$ & $0.975 \pm 0.000$  & $0.092 \pm 0.000$ \\
 & w 10\% \(C_\alpha\) training  & $0.963 \pm 0.001$ & $0.262 \pm 0.000$ & $0.974 \pm 0.0020$ & $0.092 \pm 0.000$ \\
 & w/o \(C_\alpha\) training     & $0.732 \pm 0.001$ & $0.308 \pm 0.001$ & $0.989 \pm 0.000$  & $0.091 \pm 0.001$ \\
\midrule
\multirow{3}{*}{PRB} 
 & w 25\% \(C_\alpha\) training  & $0.996 \pm 0.000$ & $0.162 \pm 0.001$ & $0.993 \pm 0.000$ & $0.071 \pm 0.000$ \\
 & w 10\% \(C_\alpha\) training  & $0.988 \pm 0.000$ & $0.171 \pm 0.001$ & $0.995 \pm 0.000$ & $0.070 \pm 0.001$ \\
 & w/o \(C_\alpha\) training     & $0.784 \pm 0.001$ & $0.225 \pm 0.000$ & $0.996 \pm 0.000$ & $0.069 \pm 0.000$ \\
\bottomrule
\end{tabular}
\vspace{0.05in}
\caption{Multi-resolution adaptation on A3D, BBA, and PRB. A model pretrained on \(C_\alpha\) data is fine-tuned on the \(C_\alpha\)+COM task with varying fractions of replayed \(C_\alpha\) samples and evaluated at both resolutions.
}
\label{tab:results}
\end{table}

\section{Evaluation Metrics}
\label{app:metrics}
For each trajectory containing \(K\) frames, we generate \(G=3\) independent samples per frame report metrics averaged over all frames and samples. Here, \(k\) indexes frames and \(g\) indexes samples.

\paragraph{1) Bond quality score \(\uparrow\)~\citep{jones2023diamondback}.}
Bond quality measures the fraction of covalent bonds whose predicted lengths are within \(10\%\) of the reference values:
\[
\mathrm{Bond}
=
\frac{1}{GK}
\sum_{g,k}
\frac{1}{|\mathcal{B}_k|}
\sum_{(i,j)\in\mathcal{B}_k}
\mathbf{1}\!\left(\delta_{ij}^{(k,g)}\le 0.1\right),
\]
where \(\delta_{ij}^{(k,g)}\) is the relative bond-length error of bond \((i\,j)\), and \(\mathcal B_k\) denotes the set of bonded atom pairs in frame \(k\). Higher values indicate better prediction, with \(1\) being optimal.

\paragraph{2) Clash score (\%) \(\downarrow\)~\citep{jones2023diamondback}.}
Clash score quantifies the percentage of residues involved in steric overlaps:
\[
\begin{aligned}
\mathrm{Clash}
&=
\frac{100}{GK}
\sum_{g=1}^{G}\sum_{k=1}^{K}
\frac{1}{N_k}
\sum_{r=1}^{N_k}
\mathbf{1}\left(\min_{\substack{
i\in\mathcal{A}_{k,r},\;
j\in\mathcal{A}_{k,s}\\
s\neq r
}}
\left\|
\mathbf{\hat{x}}_{i}^{(k,g)}
-
\mathbf{\hat{x}}_{j}^{(k,g)}
\right\|_2
< 0.12\,\mathrm{nm}
\right),
\end{aligned}
\]
where \(N_k\) is the number of residues and \(\mathcal{A}_{k,r}\) denotes the atoms in residue \(r\). Lower values are better, with \(0\%\) being optimal. For DNA--protein complexes, clash scores are computed only for the protein component.

\paragraph{3) RMSD \(\downarrow\)~\citep{McGibbon2015MDTraj}.}
Root-mean-square deviation (RMSD) measures the average structural error relative to the all-atom reference:
\[
\mathrm{RMSD}
=\frac{1}{GK}\sum_{g=1}^{G}\sum_{k=1}^{K}
\sqrt{
\frac{1}{|\mathcal A_k|}
\sum_{i\in\mathcal A_k}
\left\|
\hat{\mathbf x}_i^{(k,g)}
-\mathbf x_i^{(k,\mathrm{AA})}
\right\|_2^2
}.
\]
Here, \(\mathcal{A}_k\) denotes the set of evaluated atoms in frame \(k\), and \(\mathbf{x}^{(k,AA)}\) denotes the reference coordinates. Lower values indicate more accurate reconstruction.

\paragraph{4) DNA base-pair F1 (\(\uparrow\))~\citep{wang3DStructureStability2025,kretschAssessmentNucleicAcid2026}.} DNA F1 evaluates the recovery of Watson--Crick base pairs. Base pairs are identified in both reference and generated structures using the same geometry-based hydrogen-bond criterion. A predicted pair is considered correct if the corresponding nucleotide pair is present in the reference structure. The score is defined as
\[
F_1 = \frac{2TP}{2TP + FP + FN},
\]
where $TP$, $FP$, and $FN$ denote the numbers of true positives, false positives, and false negatives, respectively.

\section{DNA-Protein Force-Field Computations}
\label{app:forcefield}
The supervised force-field alignment objective uses per-atom electrostatic forces as training targets. 
Each DNA--protein complex trajectory is accompanied by a fully atomistic AMBER topology file, which specifies the parameterized force field for both the protein (ff14SB family) and DNA (bsc1 family) components of the system.
The saved trajectories and topologies are solute-only: explicit water and
ions are stripped in the data. We therefore apply a Generalized Born correction (the OBC1
variant~\citep{onufrievExploringProteinNative2004}) to approximate the explicit water force-field, using the \texttt{mbondi} atomic radii already
encoded in the \texttt{prmtop} file, as a screening term added to the bare
Coulomb interaction.  Systems are parameterized and forces are evaluated with
OpenMM~\citep{eastmanOpenMM8Molecular2024}.

\end{appendices}

\end{document}